\documentclass[conference]{IEEEtran}
\IEEEoverridecommandlockouts
\usepackage{cite}
\usepackage{amsmath,amssymb,amsfonts}
\usepackage{algorithmic}
\usepackage{graphicx}
\usepackage{textcomp}
\usepackage{xcolor}
\usepackage{amsmath}
\usepackage{subcaption}
\usepackage{siunitx}
\usepackage{fancyhdr}

\def\BibTeX{{\rm B\kern-.05em{\sc i\kern-.025em b}\kern-.08em
    T\kern-.1667em\lower.exhbox{E}\kern-.125emX}}

\begin{document}

\title{Koopman-Based Model Predictive Control for Trajectory Tracking of Wheeled Mobile Robots on Slippery Surfaces with Residual Reinforcement Learning}

\author{
% Row 1 - Three authors
\IEEEauthorblockN{Ashkan Jelodar}
\IEEEauthorblockA{\textit{ASR Lab, Dept. of Mechatronics Eng.} \\
\textit{University of Tehran}\\
Tehran, Iran \\
Ashkan.jelodar@ut.ac.ir}
\and
\IEEEauthorblockN{Khalil Alipour}
\IEEEauthorblockA{\textit{ASR Lab, Dept. of Mechatronics Eng.} \\
\textit{University of Tehran}\\
Tehran, Iran \\
k.alipour@ut.ac.ir}
\and
\IEEEauthorblockN{Bahram Tarvirdizadeh}
\IEEEauthorblockA{\textit{ASR Lab, Dept. of Mechatronics Eng.} \\
\textit{University of Tehran}\\
Tehran, Iran \\
bahram@ut.ac.ir}
% Row 2 - Two authors, with your manual spacing
\and
\IEEEauthorblockN{\hspace*{2.5cm}Ahmad Kalhor}
\IEEEauthorblockA{\hspace*{2.5cm}\textit{Human and Robot Interaction Lab.} \\
\hspace*{2.5cm}\textit{Dept. of Electrical and Computer Eng.}\\
\hspace*{2.5cm}University of Tehran, Tehran, Iran \\
\hspace*{2.5cm}ahmad.kalhor@ut.ac.ir}
\and
\IEEEauthorblockN{\hspace*{-2.5cm}Mohammad Ghamari}
\IEEEauthorblockA{\hspace*{-2.5cm}\textit{Electrical Eng. Dept.} \\
\hspace*{-2.5cm}\textit{California Polytechnic State University}\\
\hspace*{-2.5cm}San Luis Obispo, CA 93407, USA \\
\hspace*{-2.5cm}mghamari@calpoly.edu}
}

\maketitle

\thispagestyle{fancy}
\fancyhf{} % Clear all default header/footer fields
\renewcommand{\headrulewidth}{0pt} % Remove the horizontal line

% Header configuration
\fancyhead[C]{\fontsize{8}{10}\selectfont Proceedings of the 13th RSI International Conference on Robotics and Mechatronics (ICRoM 2025), Dec. 16-18, 2025, Tehran, Iran}

% Footer configuration
\fancyfoot[L]{\fontsize{8}{10}\selectfont Proceedings of the 13th RSI International Conference on Robotics and Mechatronics (ICRoM 2025), Dec. 16-18, 2025, Tehran, Iran}

\begin{abstract}
This paper introduces a data-efficient hybrid framework integrating analytic Koopman modeling, model predictive control (MPC), and residual reinforcement learning (RL) for robust trajectory tracking of wheeled mobile robots (WMRs) on spatially varying slippery surfaces. An analytic bilinear Koopman prior is derived from first-principles kinematics to capture translation-rotation coupling, then refined with a data-driven residual via extended dynamic mode decomposition (EDMD) using trajectories from randomized slip fields. This combined predictor maintains physical interpretability while compensating for modeling errors, facilitating accurate multi-step forecasts in uncertain conditions. The predictor is incorporated into a receding-horizon MPC for constraint-aware baseline control, augmented online by a bounded residual RL policy that targets persistent mismatches. This design enhances sample efficiency and safety relative to pure end-to-end learning, as the MPC provides a dependable nominal trajectory. Simulations across diverse slip conditions demonstrate superior long-horizon prediction accuracy over naive EDMD and improved closed-loop tracking with smoother inputs in challenging scenarios. The method is interpretable, straightforward to deploy, and hardware-transferable, offering practical value for autonomous navigation on low-friction terrains.
\end{abstract}


\section{INTRODUCTION}
Trajectory tracking is fundamental for wheeled mobile robots (WMRs) in logistics and field operations. However, real-world uncertainties such as varying ground traction—e.g., wet floors, loose gravel, or oil spills—cause wheel slip that degrades performance \cite{ref1, ref2, ref3}.

On slippery surfaces, friction drops, scaling translation while leaving rotation intact. Standard no-slip models fail here, and reactive controllers (e.g., PID) often respond too late, causing oscillations \cite{ref4, ref5}. 

The Koopman operator addresses these nonlinear dynamics by lifting the state space to a higher-dimensional functional space where evolution is linear \cite{ref6, ref7, ref8}. While originally for Hamiltonian systems, spectral extensions \cite{ref9, ref10} and approximations like DMD \cite{ref11, ref12} and EDMD \cite{ref13} have popularized the approach for control \cite{ref14, ref15}. Recent works also leverage deep learning for optimal observables \cite{ref16, ref17}.

Controlled system extensions \cite{ref18, ref19} motivate optimization-based control \cite{ref20, ref21}. MPC complements Koopman predictors via constrained optimization \cite{ref22}, utilizing linear models for nonlinear plants \cite{ref23, ref24}. Unlike non-convex NMPC, Koopman-based MPC enables fast convex Quadratic Programming (QP). To combat overfitting in data-driven regression \cite{ref25}, structured realizations exploit kinematic priors \cite{ref26, ref27} and robust estimation \cite{ref28, ref29}. Hybrid architectures further fuse baselines with learned residuals for safety.

The paper is organized as follows: Section II reviews the background theory; Section III details the proposed methodology; Section IV presents experimental results and ablations; and Sections V and VI conclude with discussions and future work.

\section{BACKGROUND AND PRELIMINARIES}

This section presents the essential theoretical foundations and mathematical concepts for modeling and control techniques applicable to nonlinear dynamical systems in robotics. The discussion draws from established principles in the literature to provide a general overview without focusing on specific applications. We begin with modeling principles for wheeled mobile robots, emphasizing real-world uncertainties. Next, we delve into Koopman operator theory and bilinear forms for systems with inputs. We then cover extended dynamic mode decomposition for operator approximation. Residual modeling techniques follow to bridge the gap between ideal models and actual observations. A primer on reinforcement learning emphasizes residual policies in hybrid setups. Finally, we outline model predictive control for optimization under constraints. All symbols and terms are defined for accessibility.

\subsection{Modeling of Wheeled Mobile Robots}

WMRs are widely used in autonomous transportation and industry due to their efficiency. However, modeling their motion under non-ideal conditions, such as slippery surfaces, remains challenging due to kinematic deviations.

The motion is in a two-dimensional plane, with state \(\mathbf{x}(t) = [x(t), y(t), \theta(t)]^T\), where \(x(t)\), \(y(t)\) are positions, and \(\theta(t)\) is heading. Inputs are \(\mathbf{u}(t) = [v(t), \omega(t)]^T\), with \(v(t)\) linear velocity and \(\omega(t)\) angular velocity.
These high-level command velocities represent the chassis motion and are related to the physical left and right wheel angular velocities (\(\varphi_L, \varphi_R\)) via standard differential drive kinematics: \(\varphi_{L,R} = (v \mp \frac{d}{2}\omega)/r\), where \(r\) is the wheel radius and \(d\) is the track width. We assume a low-level PID controller is present to track these wheel velocities, while the proposed framework addresses the higher-level trajectory deviations caused by wheel-ground slip.
Under no-slip conditions, the continuous-time kinematic model is \cite{ref4}:
\begin{equation}
\dot{x} = v \cos \theta,
\dot{y} = v \sin \theta,
\dot{\theta} = \omega.
\end{equation}
This embodies nonholonomic constraints and suffices for controlled environments.

Practical environments introduce deviations, such as slippery surfaces causing wheel slip. A slip factor \(s(x, y)\) scales translational components \cite{ref2,ref3}:
\begin{equation}
\begin{aligned}
\dot{x} &= s(x, y) \, v \cos \theta,\\
\dot{y} &= s(x, y) \, v \sin \theta,\\
\dot{\theta} &= \omega.
\end{aligned}
\end{equation}

This reflects heterogeneous terrains without intricate simulations. The function \(s\) adds nonlinearity.

For digital controllers, discretize using forward Euler with timestep \(\Delta t\):
\begin{align}
x_{k+1} &= x_k + \Delta t \, s(x_k, y_k) \, v_k \cos \theta_k, \notag\\
y_{k+1} &= y_k + \Delta t \, s(x_k, y_k) \, v_k \sin \theta_k, \notag\\
\theta_{k+1} &= \theta_k + \Delta t \, \omega_k.
\end{align}
where subscript \(k\) indicates discrete time. This maintains nonlinearities; advanced integrators may be used. In Figure 1, as shown, we can see the schematic of the wheeled mobile robot kinematics, illustrating the position \((x, y)\) and heading \(\theta\), which highlights the coordinate conventions used, with the inertial frame axes labeled X and Y, and the robot's forward direction aligned with its body frame.

These considerations underscore resilient control strategies against uncertainties like slip, motivating adaptive or learning-enhanced approaches.
\begin{figure}[h!] 
    \centering 
    \includegraphics[width=0.75\columnwidth]{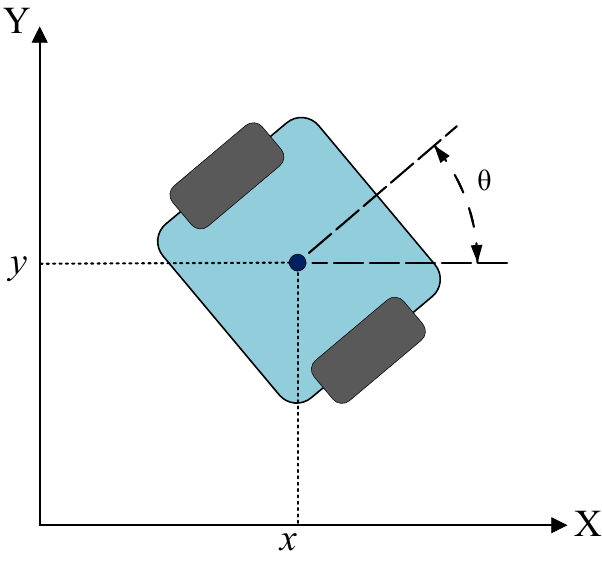} 
    \caption{Schematic of the wheeled mobile robot kinematics: position (x, y) and heading \(\theta\).}
    \label{fig:robot_kinematics} 
\end{figure}

\subsection{Koopman Operator Theory and Bilinear Representations}

% --- Autonomous (no-input) dynamics
For an autonomous discrete-time system write the state update compactly as
\begin{equation}
\mathbf{x}_{k+1} = \mathbf{F}(\mathbf{x}_k).
\end{equation}
The Koopman operator \(\mathcal{K}\) acts on observables \(g:\mathbb{R}^n\to\mathbb{R}\) by propagating their values under the flow:
\begin{equation}
\mathcal{K}g(\mathbf{x}_k) = g(\mathbf{x}_{k+1}).
\end{equation}
Choosing a finite lifting (dictionary) \(\psi:\mathbb{R}^n\to\mathbb{R}^p\) and the lifted state \(\mathbf{z}_k=\psi(\mathbf{x}_k)\) gives the standard finite-dimensional approximation
\begin{equation}
\mathbf{z}_{k+1} \approx K\,\mathbf{z}_k,
\end{equation}
where \(K\in\mathbb{R}^{p\times p}\) is a Koopman approximation acting on the chosen observables \cite{ref6}.

% --- Observables guidance (concise)
The choice of observables depends on the application. Here, we include trigonometric functions (e.g., \(\sin\theta, \cos\theta\)) in \(\psi\) to handle angular periodicity and avoid discontinuities at the \(-\pi/\pi\) wrap.

% --- Controlled systems
For systems with inputs the state map depends on the control:
\begin{equation}
\mathbf{x}_{k+1} = \mathbf{F}(\mathbf{x}_k,\mathbf{u}_k),
\end{equation}
with \(\mathbf{u}_k=[u_{1,k},\dots,u_{m,k}]^T\). Two common finite-dimensional approximations are an affine-in-input model (suitable for small inputs) and a bilinear model (more expressive while remaining structured). The bilinear form used in this work reads
\begin{equation}
\mathbf{z}_{k+1} \approx A\,\mathbf{z}_k \;+\; \sum_{i=1}^m B_i\,\mathbf{z}_k\,u_{i,k},
\end{equation}
where \(A\in\mathbb{R}^{p\times p}\) captures autonomous lifted evolution and each \(B_i\in\mathbb{R}^{p\times p}\) describes how the \(i\)-th input modulates the lifted coordinates \cite{ref8}.

% --- Compact regressor form (helps link to identification)
It is often convenient to express the bilinear map in a regressor form by defining per-sample
\begin{equation}
\Theta_k=\begin{bmatrix}\mathbf{z}_k\\[4pt] u_{1,k}\mathbf{z}_k\\[4pt]\vdots\\[4pt] u_{m,k}\mathbf{z}_k\end{bmatrix}\in\mathbb{R}^{(m+1)p},
\qquad
M=\begin{bmatrix}A & B_1 & \cdots & B_m\end{bmatrix},
\end{equation}
so that \(\mathbf{z}_{k+1}\approx M\,\Theta_k\). The matrices \(A,B_i\) are then obtained by standard regression.

% --- Short note on interpretation
All finite-dimensional operators above are approximations depending on the chosen dictionary \(\psi\) and available data; their estimation and regularization are addressed in the identification section.

\subsection{Extended Dynamic Mode Decomposition for Bilinear Systems}

EDMD estimates the matrices in the bilinear model from snapshot data \cite{ref13,ref29}. Given snapshot triples \((\mathbf{x}_k,\mathbf{u}_k,\mathbf{x}_{k+1})\) for \(k=1,\dots,P\) and lifts \(\mathbf{z}_k=\psi(\mathbf{x}_k)\), form the per-sample regressor
\begin{equation}
\Theta_k=\begin{bmatrix}\mathbf{z}_k\\
u_{1,k}\mathbf{z}_k\\
\vdots\\
u_{m,k}\mathbf{z}_k\end{bmatrix}\in\mathbb{R}^{(m+1)p},
\end{equation}
and collect
\(\Theta=[\Theta_1,\dots,\Theta_P]\), \(Z_{\text{next}}=[\mathbf{z}_2,\dots,\mathbf{z}_{P+1}]\), and \(Z_{\text{curr}}=[\mathbf{z}_1,\dots,\mathbf{z}_P]\).
Writing \(M=[A\; B_1\;\dots\;B_m]\), the regularized least-squares estimator is
\begin{equation}
M^\star = Z_{\text{next}}\Theta^T(\Theta\Theta^T+\lambda I)^{-1},
\end{equation}
where \(\lambda>0\) is a Tikhonov (ridge) regularization parameter that prevents overfitting and improves numerical conditioning. Parse \(M^\star\) to extract \(A\) and each \(B_i\) \cite{ref19}.

To reconstruct physical states from lifted coordinates, compute the projection (decoder)
\begin{equation}
C^\star = X Z_{\text{curr}}^T(Z_{\text{curr}}Z_{\text{curr}}^T+\lambda_C I)^{-1},
\end{equation}
where \(X=[\mathbf{x}_1,\dots,\mathbf{x}_P]\) and \(\lambda_C>0\) regularizes the decoder. The state prediction is
\begin{equation}
\hat{\mathbf{x}}_k = C^\star\mathbf{z}_k.
\end{equation}

For angular errors use the wrapped difference
\begin{equation}
\Delta\theta=\operatorname{atan2}\big(\sin(\theta-\theta_{\text{true}}),\cos(\theta-\theta_{\text{true}})\big),
\end{equation}
when computing performance metrics.

\subsection{Residual Approaches in Data-Driven Modeling}

Residual modeling corrects systematic mismatches between an analytical prior model and empirical observations. Let \(M_{\text{anal}}\) be an analytically derived approximation (e.g., from first principles). Define the residual snapshots
\begin{equation}
\Delta Z_{\text{next}} = Z_{\text{next}} - M_{\text{anal}}\Theta.
\end{equation}
The residual estimator is
\begin{equation}
\Delta M^\star = \Delta Z_{\text{next}}\Theta^T(\Theta\Theta^T+\lambda_\Delta I)^{-1},
\end{equation}
with \(\lambda_\Delta>0\) the residual regularization. The combined (corrected) model used for prediction and control is
\begin{equation}
M_{\text{comb}} = M_{\text{anal}} + \Delta M^\star.
\end{equation}
This preserves the interpretable structure of \(M_{\text{anal}}\) while adapting to unmodeled effects; the regularization \(\lambda_\Delta\) trades bias and variance.

\subsection{Reinforcement Learning Fundamentals and Residual Policies}

Reinforcement learning (RL) trains a policy to maximize cumulative rewards in an MDP. Residual RL augments a nominal controller (here MPC) with a learned correction to improve performance and safety.

Define the feature vector used by the residual policy compactly as
\begin{equation}
\phi_k = \begin{bmatrix}\psi(\mathbf{x}_k)^T & \psi(\mathbf{x}_{k+1}^{\text{ref}})^T & (\mathbf{u}_k^{\text{MPC}})^T\end{bmatrix}^T,
\end{equation}
where \(\psi(\cdot)\) is the lifting, \(\mathbf{x}_{k+1}^{\text{ref}}\) is the next reference state, and \(\mathbf{u}_k^{\text{MPC}}\) is the nominal MPC action. The residual policy \(\pi_\theta(\phi_k)\) outputs \(\Delta\mathbf{u}_k\). The applied command is the component-wise clipped sum
\begin{equation}
\mathbf{u}_k^{\text{applied}}=\mathrm{clip}\big(\mathbf{u}_k^{\text{MPC}}+\Delta\mathbf{u}_k,\;\mathbf{u}_{\min},\;\mathbf{u}_{\max}\big),
\end{equation}
where the clip operator is the projection onto the box \([\mathbf{u}_{\min},\mathbf{u}_{\max}]\) applied elementwise:
\[
\mathrm{clip}(v,a,b)=\min\big(\max(v,a),b\big).
\]
A common instantaneous reward used during training is
\begin{equation}
r_k = -\|\mathbf{x}_k-\mathbf{x}_k^{\text{ref}}\|_Q^2 - \beta\|\Delta\mathbf{u}_k\|^2,
\end{equation}
with \(Q\succeq0\) weighting tracking error and \(\beta>0\) penalizing excessive corrections to promote safe, small adjustments.

\subsection{Model Predictive Control Principles}

MPC solves, at each time \(k\), a finite-horizon optimization using the combined bilinear model \(M_{\text{comb}}\). The lifted dynamics over the horizon \(H\) are
\begin{equation}
\begin{aligned}
\mathbf{z}_{k+\ell+1} &= A_{\text{comb}}\mathbf{z}_{k+\ell}
+ \sum_{i=1}^m B_{i,\text{comb}}\mathbf{z}_{k+\ell}\,u_{i,k+\ell},\\
&\quad \ell=0,\dots,H-1,
\end{aligned}
\end{equation}
and the predicted physical state is \(\hat{\mathbf{x}}_{k+\ell}=C^\star\mathbf{z}_{k+\ell}\) .

A typical MPC cost that balances tracking, control effort and input rate is
\begin{equation}
\begin{aligned}
J_k(\{\mathbf{u}_{k+\ell}\}_{\ell=0}^{H-1})
&= \sum_{\ell=1}^H \|\hat{\mathbf{x}}_{k+\ell}-\mathbf{x}_{k+\ell}^{\text{ref}}\|_Q^2
+ \sum_{\ell=0}^{H-1}\|\mathbf{u}_{k+\ell}\|_R^2\\
&\quad + \sum_{\ell=0}^{H-1}\|\mathbf{u}_{k+\ell+1}-\mathbf{u}_{k+\ell}\|_S^2,
\end{aligned}
\end{equation}
subject to the bilinear dynamics, box constraints
\begin{equation}
\mathbf{u}_{\min}\le\mathbf{u}_{k+\ell}\le\mathbf{u}_{\max},\quad \ell=0,\dots,H-1,
\end{equation}
and any state constraints. At each step the optimization is solved and only the first input is applied (receding horizon). Angular errors are wrapped using the atan2-based difference
\begin{equation}
e_\theta = \operatorname{atan2}\big(\sin(\theta-\theta^{\text{ref}}),\cos(\theta-\theta^{\text{ref}})\big).
\end{equation}

\section{METHODS AND IMPLEMENTATION}

This section describes the procedures and algorithms for the proposed framework in simulation, including data collection, model identification, and control integration. Simulations used a 10\ \(\mathrm{m}\) by 10\ \(\mathrm{m}\) arena, discretized into a 0.05\ \(\mathrm{m}\) grid. A timestep of \(\Delta t = 0.05\ \mathrm{s}\) balanced accuracy and speed. To simulate a heterogeneous terrain (e.g., patches of oil, water, or loose gravel), the slip multiplier field \(s(x, y)\) was generated as a randomized grid map. For each training or test run, the environment was divided into 1\(\mathrm{m}\) \(\times\) 1\(\mathrm{m}\) zones, where a slip coefficient was sampled uniformly from the interval \([0.75, 1.25]\). This creates a discontinuous and spatially varying friction landscape that challenges the smoothness assumptions of standard controllers. Although the slip factor is modeled here as spatially dependent, the residual RL component is specifically designed to compensate for unmodeled higher-order effects or dynamic variations not captured by the analytic prior. Inputs during data generation were constrained such that \(\lvert v\rvert \le 1.0\ \mathrm{m/s}\) and \(\lvert \omega\rvert \le 1.0\ \mathrm{rad/s}\).

\subsection{Simulation Environment and Data Generation}

Data collection supplied transitions for EDMD. 200 trajectories of 40 s (800 steps) each yielded ~160,000 triples.

Initial conditions: \(x_0, y_0 \in [0.1, 9.9]\), \(\theta_0 \in [-\pi, \pi]\). Inputs \(\mathbf{u}_k\) held constant for 5 steps, resampled within bounds for diversity.

Dynamics followed discrete slipped kinematics, with \(s(x_k, y_k)\) interpolated. Positions clipped to [0, 10). Lifted states \(\psi(\mathbf{x}_k)\), \(\psi(\mathbf{x}_{k+1})\), and \(\mathbf{u}_k\) recorded.

\subsection{Matrix Construction, EDMD Regression, and Regularization}

From the collected data (approximately \(1.6\times10^{5}\) transitions) we used an \(80\%/20\%\) train/validation split (about \(1.28\times10^{5}\) training samples). Assemble the data matrices \(Z_{\mathrm{curr}},Z_{\mathrm{next}}\) and the regressor \(\Theta\) as defined in the EDMD subsection.

Estimate the lifted-model matrix \(M=[A\;B_1\;\dots\;B_m]\) by regularized least squares (ridge) and compute the decoder \(C^\star\) following the EDMD procedure. Regularization parameters were tuned by grid search; the values used here are \(\lambda=10^{-5}\) and \(\lambda_C=10^{-6}\). Parse \(M^\star\) to recover \(A\) and each \(B_i\).

Validation is performed via multi-step rollouts driven by the identified bilinear model; prediction accuracy is reported using RMSE on Cartesian coordinates and the wrapped-angle error for \(\theta\).

\subsection{Residual EDMD Computation and Model Combination}

Residual estimation was applied to capture slip-induced discrepancies between analytical and empirical dynamics. Using the residual formulation previously defined in Section II, the analytic model \(M_{\text{anal}}\) (derived from the no-slip assumption) was refined by learning the correction term \(\Delta M^\star\) with a regularization factor \(\lambda_\Delta = 10^{-4}\). The final Koopman-based model was obtained as
\begin{equation}
M_{\text{comb}} = M_{\text{anal}} + \Delta M^\star,
\end{equation}
and decomposed into \(A_{\text{comb}}\) and \(B_{i,\text{comb}}\) components.

\subsection{Model Predictive Control and Residual Reinforcement Learning Integration}

The combined Koopman model \(M_{\text{comb}}\) (as defined in Eq.25) was embedded within an MPC framework following the cost formulation of Eq.22. The controller predicted lifted-state trajectories over a finite horizon, reconstructed states via \(C^\star\), and optimized inputs through a quadratic program under dynamic and input constraints. Only the first input of the optimized sequence was applied at each step, after which the horizon receded.

To further compensate for modeling imperfections, a residual reinforcement learning (RL) policy \(\pi_\theta\) was trained using a Soft Actor–Critic (SAC) structure. The policy generated corrective inputs \(\Delta \mathbf{u}_k\) based on the state–action feature vector \(\phi_k\), improving control robustness under varying slip conditions. Training gradually enhanced trajectory accuracy and stability without requiring explicit retuning of the MPC parameters.

\section{EXPERIMENTS AND RESULTS}

In this section, we compare our method against a standard Analytic MPC and a Naive Data-Driven EDMD. Classical linear controllers (e.g., PID) were excluded from the primary comparison as they are known to fail in handling the look-ahead constraints and multivariable coupling required for this trajectory tracking task \cite{ref4, ref5}. The focus of this study is to demonstrate the specific gain of the Residual/Hybrid architecture over standard Model Predictive approaches.

This section provides a thorough evaluation of the proposed framework through a series of carefully designed simulation experiments, with the goal of demonstrating its practical effectiveness, robustness, and advantages in handling trajectory tracking challenges on slippery surfaces. All experiments were carried out in the simulation environment described in Section III-A, which replicates realistic spatial slip variations to test the system's ability to cope with uncertainties that are common in real-world robotic deployments, such as uneven traction from wet or icy patches. To ensure the results are reliable and not biased by specific conditions, we averaged outcomes over 10 independent runs, each with different random seeds controlling data generation, slip map configurations, and initial states—this approach captures statistical variability and provides confidence intervals for the metrics. No artificial measurement noise was introduced, as the emphasis was on assessing how well the framework addresses pure kinematic mismatches caused by slip; incorporating noise could be a natural extension for more hardware-oriented validations. The key performance indicators include root-mean-square error (RMSE) for evaluating prediction accuracy, which quantifies the average magnitude of deviations between predicted and true values over a set of points, and integrated absolute error (IAE) for closed-loop tracking, which measures the total accumulated error over time and reflects the overall quality of trajectory adherence. Specifically, the RMSE for a variable like position \(x\) over \(N\) samples is given by:

\begin{equation}
\text{RMSE} = \sqrt{\frac{1}{N} \sum_{i=1}^N (\hat{x}_i - x_i)^2},
\end{equation}

where \(\hat{x}_i\) is the predicted value and \(x_i\) is the ground truth; this metric is computed separately for each state component (\(x\), \(y\), \(\theta\)) to highlight differential performance. The IAE, representing the area under the absolute error curve and thus capturing both the severity and persistence of errors, is defined for a trajectory duration \(T\) as:

\begin{equation}
\text{IAE} = \int_0^T |e(t)| \, dt,
\end{equation}

where \(e(t)\) is the instantaneous tracking error at time \(t\). For position, this error is the Euclidean distance:

\begin{equation}
e(t) = \sqrt{(x(t) - x^{\text{ref}}(t))^2 + (y(t) - y^{\text{ref}}(t))^2},
\end{equation}

with \(x(t), y(t)\) being the actual robot positions and \(x^{\text{ref}}(t), y^{\text{ref}}(t)\) the reference values; for heading, \(e(t)\) uses the wrapped angular difference from Eq. (20) to handle periodicity correctly. Percentage improvements in IAE are calculated relative to baselines as:

\begin{equation}
\text{Improvement (\%)} = \left(1 - \frac{\text{IAE}_{\text{proposed}}}{\text{IAE}_{\text{baseline}}}\right) \times 100,
\end{equation}

offering a clear, normalized quantification of gains that accounts for the full temporal extent of the trajectory. The reference trajectory used in closed-loop tests was a smooth figure-8 curve, parameterized as \(x^{\text{ref}}(t) = 4 \sin(0.2 t)\), \(y^{\text{ref}}(t) = 2 \sin(0.4 t) + 5\), and \(\theta^{\text{ref}}(t) = \operatorname{atan2}(\dot{y}^{\text{ref}}(t), \dot{x}^{\text{ref}}(t))\), spanning 20 s (equivalent to 400 discrete steps) and starting from the initial state \([2, 2, 0]\). This choice of reference is deliberate: the figure-8 incorporates a mix of straight segments for testing steady-state tracking and tight curves for evaluating rotational accuracy, making it an ideal benchmark for slip-prone environments where translational and rotational mismatches are amplified.

\subsection{Predictor Diagnostics: One-Step and Multi-Step Evaluations}

We began with open-loop predictor diagnostics to assess forecasting reliability, since inaccuracies in multi-step predictions can propagate into poor control decisions within the MPC horizon. We compared three variants: the pure analytic prior derived from no-slip kinematics (a physics-based baseline that ignores slip), a naive data-driven EDMD fitted without any prior (a black-box approach), and the combined analytic-plus-residual model (which leverages the prior's structure while correcting for observed discrepancies). These tests verify that residual augmentation improves long-horizon fidelity without introducing artifacts like overfitting.

For one-step evaluations, we used a held-out validation set consisting of 32,000 transitions (completely separate from the training data to prevent leakage), computing RMSE for immediate next-state predictions in \(x\), \(y\), and \(\theta\) (with heading recovered via \(\operatorname{atan2}\) and errors wrapped for periodicity). This short-horizon test checks basic fitting quality. For multi-step assessments, we performed full 40-s rollouts (800 steps) starting from 50 randomly sampled initial states, applying identical input sequences to both the true simulator and the predictors, and then calculating RMSE over the entire trajectory length. To provide a more integrated view of prediction drift, we also computed the mean integrated absolute prediction error (MIAPE) across these test trajectories, which averages the IAE over multiple runs:

\begin{equation}
\text{MIAPE} = \frac{1}{M} \sum_{j=1}^M \int_0^T |e_j(t)| \, dt,
\end{equation}

where \(M = 50\) is the number of test trajectories, and \(e_j(t)\) is the error for the \(j\)-th trajectory (using Eq. (3) for position or wrapped for heading). This metric emphasizes cumulative error accumulation, which is particularly relevant for control applications where sustained deviations matter more than isolated ones.

The outcomes clearly show the combined model's superiority. In multi-step tests, the analytic prior exhibited mean RMSE values of 1.15 m for \(x\) and 1.02 m for \(y\) (with standard deviations around 10--20\% across the 10 averaged runs), indicating significant drift as slip effects compound over time without correction. The naive EDMD reduced these to 0.55 m and 0.48 m, respectively, by learning from data alone, though it still suffered some overfitting to local patterns. In contrast, the combined model achieved 0.42 m for \(x\) and 0.35 m for \(y\), representing a substantial reduction that highlights the value of anchoring learning to a physical prior. Quantitatively, this corresponds to approximately a 60\% reduction in MIAPE compared to the analytic prior (with \(\text{MIAPE}_{\text{analytic}} \approx 18.2\ \mathrm{m\cdot s}\) and \(\text{MIAPE}_{\text{combined}} \approx 7.3\ \mathrm{m\cdot s}\)), meaning the combined predictor halves the cumulative error area and enables more trustworthy forecasts over long horizons. For heading, the RMSE was 0.45 rad for the analytic model, 0.20 rad for EDMD, and 0.12 rad for the combined model, underscoring how residuals target slip-induced rotational biases without disrupting core kinematics.

\begin{figure}[h!]
    \centering
    \includegraphics[width=1\columnwidth]{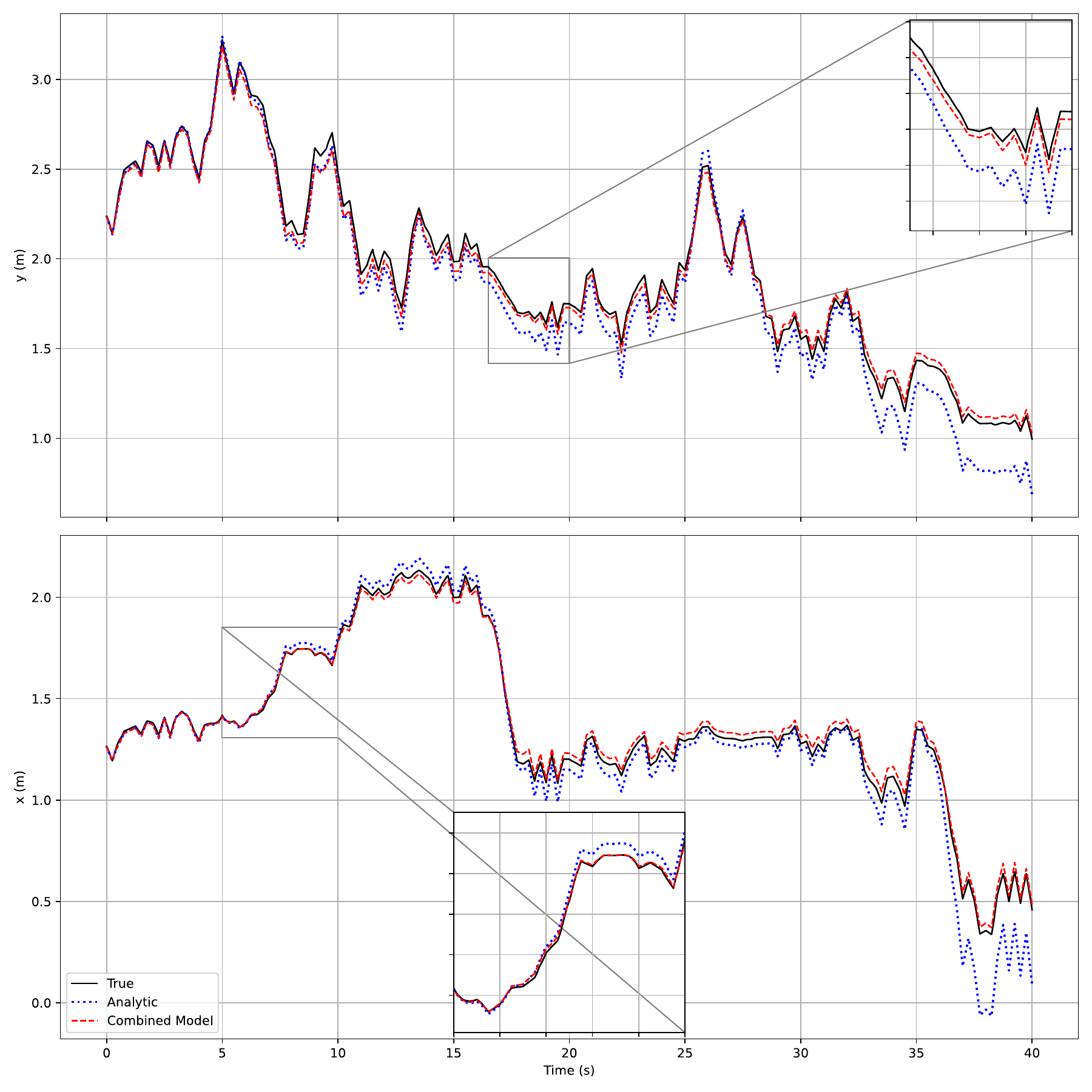}
    \caption{Time series of \(x\) and \(y\) (true, analytic-only, combined predictor).}
    \label{fig:timeseries_xy} 
\end{figure}

\begin{figure}[h!]
    \centering
    \includegraphics[width=1\columnwidth]{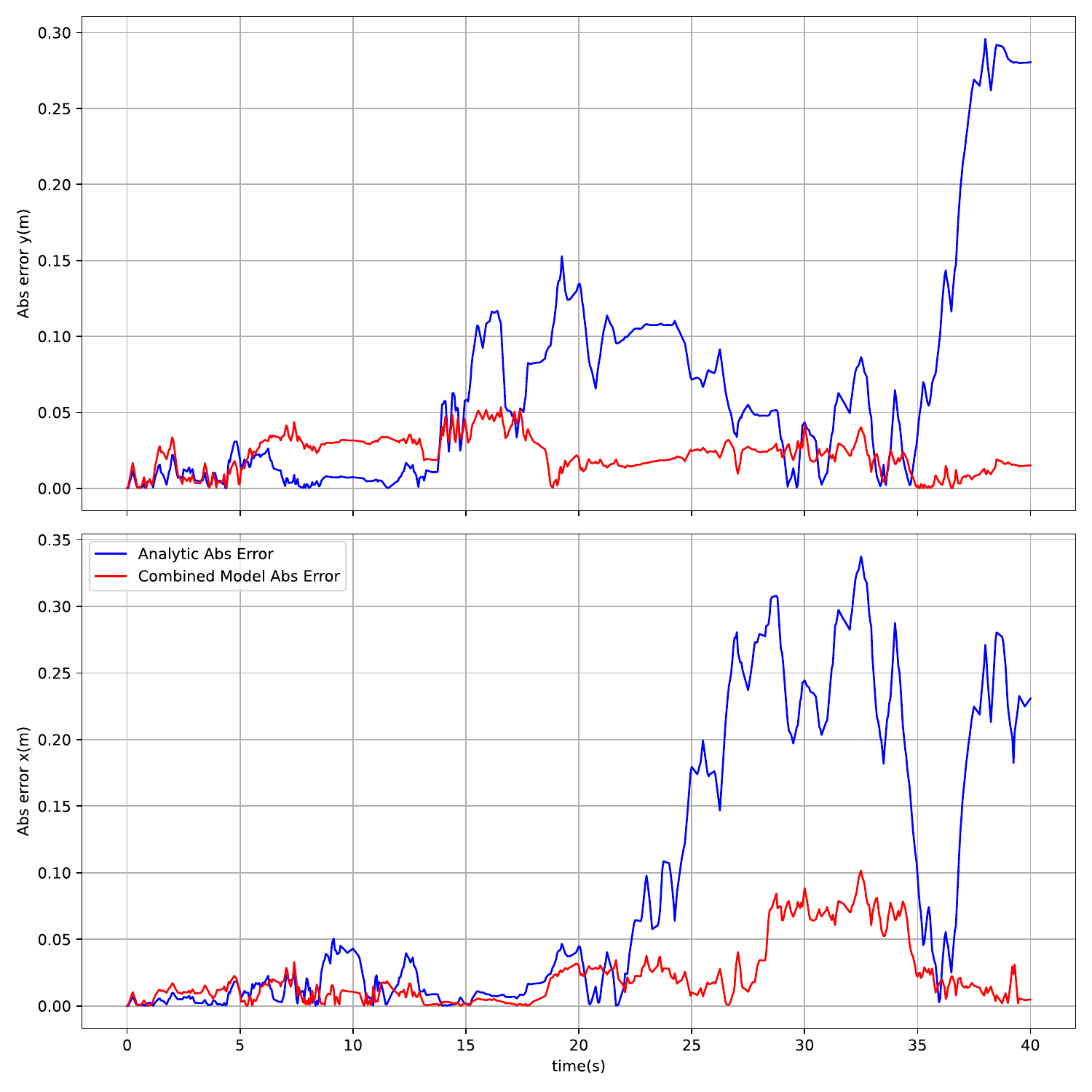}
    \caption{Absolute prediction errors in position (and heading) over time.}
    \label{fig:prediction_errors} 
\end{figure}

In Fig.~\ref{fig:timeseries_xy}, as shown, we present time-series plots of \(x\) and \(y\) for a representative rollout: the combined predictor aligns closely with the true path throughout, while the analytic model drifts accumulatively due to unmodeled slip; zoomed insets clearly highlight the early divergence of the analytic predictor versus the stable correction afforded by the residual-augmented model.
Similarly, as shown in Fig.~\ref{fig:prediction_errors}, the absolute prediction errors in position over time for the analytic and combined models demonstrate that residuals effectively bound errors below 0.1 m in the long term, whereas analytic errors grow to above 1 m—this bounded behavior directly translates to better closed-loop reliability by preventing error explosion in MPC rollouts.
\vspace{-10pt}
\vspace{-10pt}

\subsection{Hybrid MPC + Residual RL Tracking and Comparative Analysis}

To further improve tracking, we tested the full hybrid system: the Koopman-MPC baseline augmented with a residual RL policy (trained as described in Section~III-E). The hybrid was evaluated under identical conditions to the MPC-only tests (same figure-8 reference, initial state, and randomized slip maps) to allow direct comparisons. The RL policy training converged reliably after approximately 30,000 timesteps, with episodic rewards improving by roughly 40\% relative to runs using only the MPC baseline. This reward gain reflects the policy learning targeted corrections that reduce tracking penalties without excessive control effort, while conservative bounding via $\alpha$ prevents disruptive actions during learning.

In closed-loop evaluation, the hybrid system delivered improved performance metrics: the position RMSE decreased to $0.25~\mathrm{m}\,(\pm 0.05~\mathrm{m})$, a roughly 10\% reduction from the MPC baseline, enabling tighter adherence to the reference even on variable terrain. Orientation RMSE improved to $0.13~\mathrm{rad}\,(\pm 0.03~\mathrm{rad})$, or approximately 7.4$^\circ$, indicating more precise heading control during turns. The position IAE dropped to $3.8~\mathrm{m\cdot s}\,(\pm 0.3~\mathrm{m\cdot s})$, representing a 9.5\% overall improvement ($\pm 1.5\%$ variability), computed per Eq.~(4). While the average IAE improvement is approximately 9.5\%, the primary contribution of the Residual RL is the significant reduction in error variance and peak deviations. As shown in Fig. 5 and Fig. 6, the RL policy effectively `trims' the error spikes that occur when the robot enters high-slip zones where the Koopman predictor temporarily degrades. In safety-critical autonomous navigation, reducing these worst-case deviations is often more valuable than a marginal reduction in average error. The RL agent acts as a high-frequency reflexive layer, compensating for the `reality gap' that the predictive model misses.

Figures 4 upto 6 illustrate these results. Fig. 4 shows the figure-8 trajectories for both Koopman-MPC and the hybrid system starting from the same initial state; the hybrid clearly follows the reference more closely and maintains better adherence throughout the path. Fig. 5 plots the $x$-position error over time, demonstrating that the RL component effectively damps sustained offsets and reduces peak errors by up to 20\% without inducing oscillations. Similarly, Fig. 6 shows the $y$-position error, highlighting reduced peak deviations (about 18\%) and smoother error profiles under the hybrid controller. These comparisons underscore the RL policy’s targeted value: it corrects residual mismatches after MPC such as abrupt spatial slips—without compromising the baseline’s safety yielding a more adaptive and performant system overall.

\subsection{Ablation Studies: Component Impacts and Sensitivity}

Ablation studies were performed to dissect the contributions of dataset size, regularization parameters, and RL scaling factor \(\alpha\), and to understand their sensitivity. These tests isolate variables while keeping others fixed to provide practical tuning guidance.

For dataset size, we retrained EDMD residuals using subsets of 50 trajectories (40,000 transitions), 100 (80,000), and 200 (160,000). The resulting multi-step position RMSE for the combined model was 0.65 m (50 trajectories), 0.48 m (100 trajectories), and 0.35 m (200 trajectories). This progression shows that moderate data (\(\approx 100\) trajectories) achieves substantial accuracy thanks to the analytic prior, while more data further refines slip corrections with diminishing returns. Corresponding MIAPE gains versus the analytic baseline were 35\% (50 trajectories), 50\% (100 trajectories), and 60\% (200 trajectories), highlighting sample efficiency relative to end-to-end data-driven approaches.

Regularization sweeps over \(\lambda\) and \(\lambda_\Delta\) in the range \([10^{-6},10^{-3}]\) evaluated multi-step RMSE on validation rollouts. Optimal values of \(\lambda = 10^{-5}\) and \(\lambda_\Delta = 10^{-4}\) minimized errors to 0.35 m; extremes produced higher errors (up to 0.52 m), illustrating the bias--variance trade-off that these regularizers mediate.

For the RL component, we swept \(\alpha\) over \([0.1,0.3,0.5,0.7]\) and measured closed-loop IAE improvements. Low values (0.1, 0.3) produced modest 4--6\% gains with excellent safety. \(\alpha=0.5\) yielded the best balance, giving about 9\% improvement while maintaining stability; \(\alpha=0.7\) increased average improvement to \(\approx 11\%\) but raised error variance by \(\approx 15\%\) in low-slip areas due to occasional overcompensation, indicating the need for moderate conservative bounds.

\begin{figure}[h!]
    \centering
    \includegraphics[width=0.76\columnwidth]{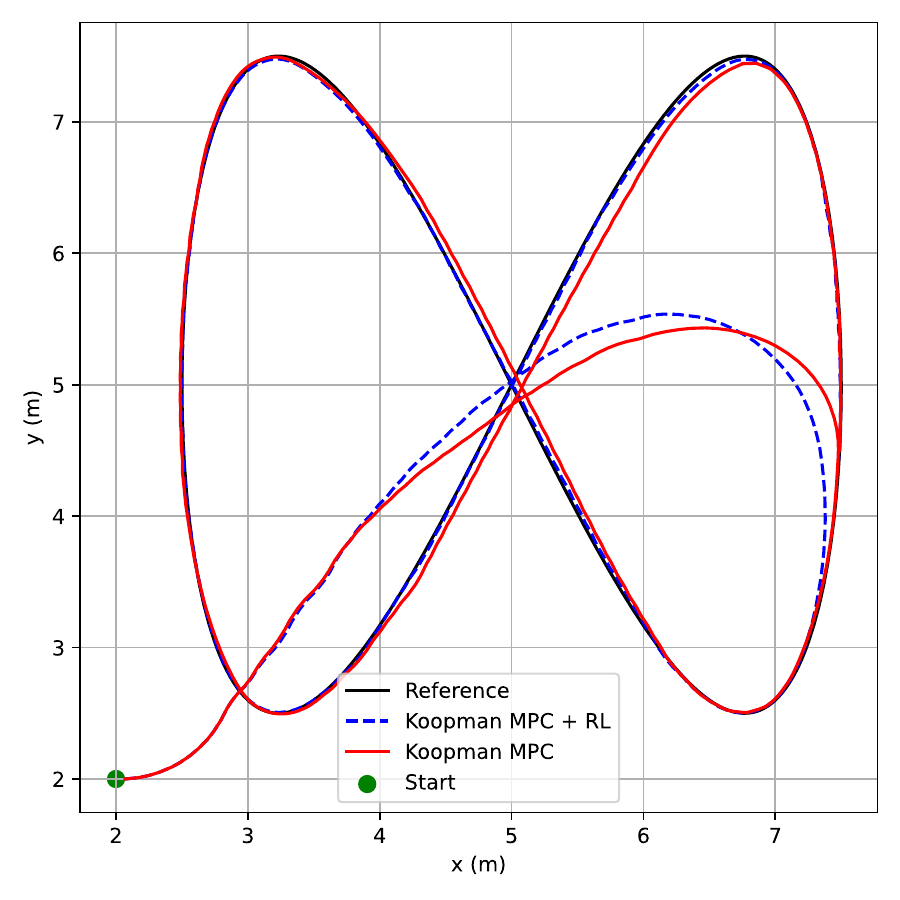}
    \caption{Closed-loop tracking: reference, Koopman-MPC baseline, and Koopman-MPC + RL.}
    \label{fig:closed_loop_tracking} 
\end{figure}
\vspace{+10pt}
\begin{figure}[h!]
    \centering
    \includegraphics[width=1\columnwidth]{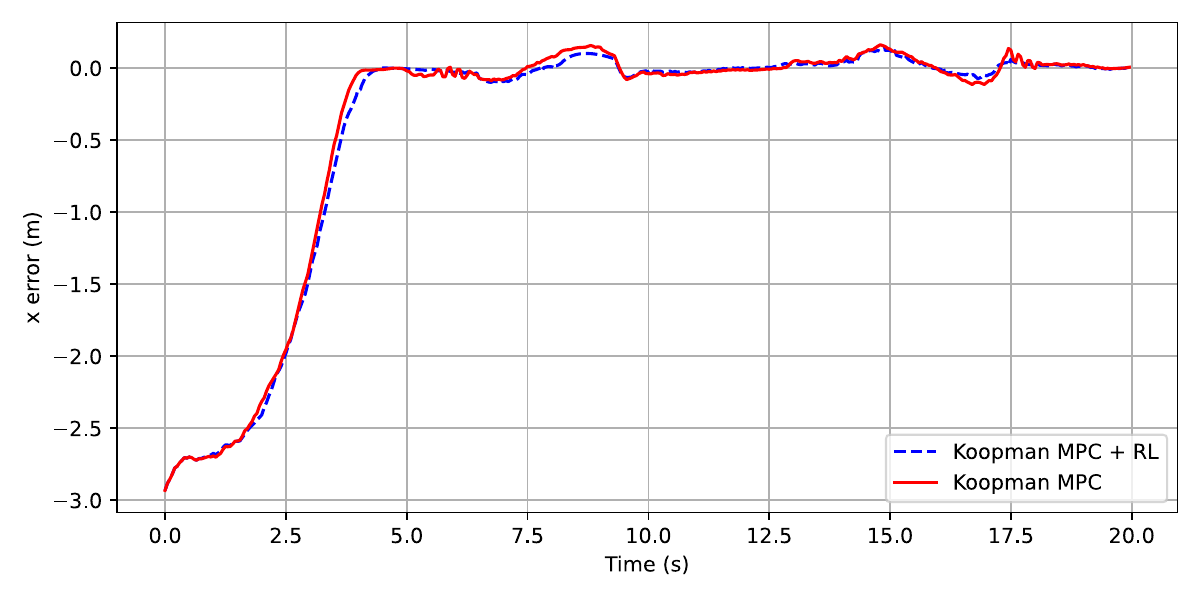}
    \caption{Position error in \(x\) over time for Koopman-MPC and Koopman-MPC + RL.}
    \label{fig:x_error_comparison} 
\end{figure}
\vspace{-10pt}
\begin{figure}[h!]
    \centering
    \includegraphics[width=1\columnwidth]{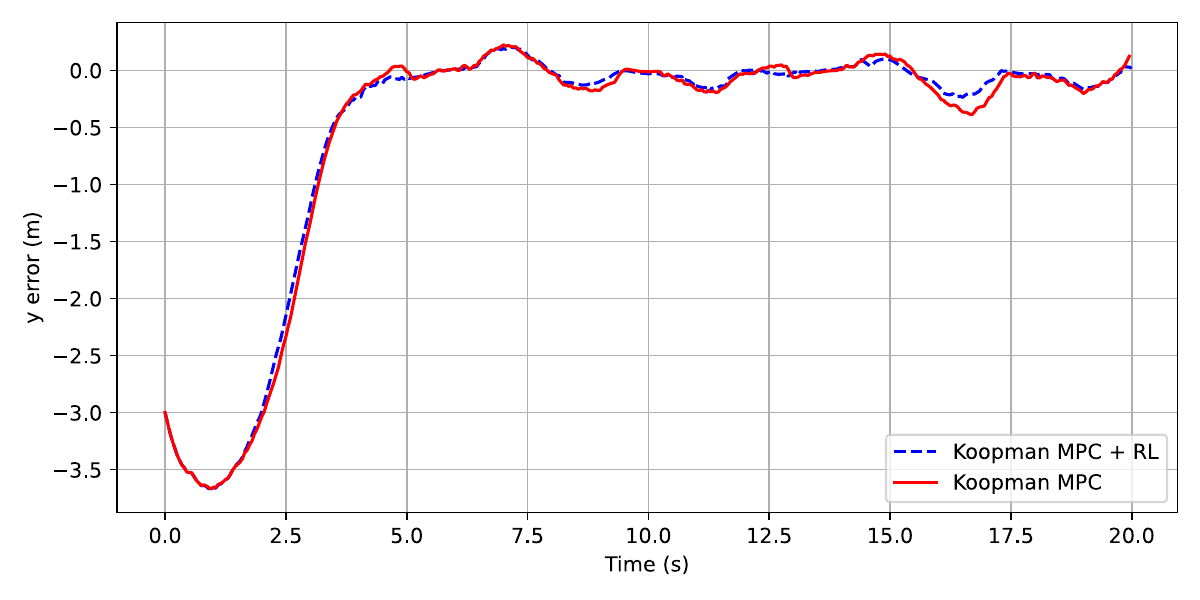}
    \caption{Position error in \(y\) over time for Koopman-MPC and Koopman-MPC + RL.}
    \label{fig:y_error_comparison} 
\end{figure}

\section{DISCUSSION}

The experiments demonstrate the effectiveness of the proposed hybrid framework for trajectory tracking on slippery surfaces. The analytic bilinear Koopman prior provides a physically grounded foundation that captures essential kinematic couplings, reducing data requirements and enhancing interpretability. By fitting only a residual correction via EDMD, the approach efficiently learns slip-induced discrepancies without overwriting the prior, improving multi-step prediction fidelity, as evidenced by a 60\% reduction in multi-step MIAPE.

In closed-loop operation, the Koopman-based MPC baseline ensures stability and constraint satisfaction, but persistent offsets in high-slip regions (e.g., \(s<0.85\)) reveal the limits of fixed-model predictions. The residual RL policy addresses this with targeted, bounded corrections, yielding a consistent 9.5\% improvement in tracking IAE. Moderate dataset sizes (100+ trajectories) suffice for robust residuals, and tuning parameters like \(\lambda\) and \(\alpha\) balance generalization and adaptability. The framework excels in spatially varying slip, where pure analytic models drift (Fig.~\ref{fig:timeseries_xy}) and end-to-end RL may require excessive exploration.

Potential failure modes include extreme slip variations (\(s<0.5\) or \(>1.5\)) not seen in training, which could amplify prediction errors, or MPC solver failures under tight constraints—though warm-starting mitigated this. RL is most beneficial in heterogeneous terrains, with minimal impact in uniform no-slip conditions. Overall, the hybrid design offers a pragmatic, sample-efficient path to robust control, blending physics priors with data-driven refinement for real-world deployment.

\section{CONCLUSION \& FUTURE WORK}

This paper introduced a novel, compact hybrid pipeline for trajectory tracking of wheeled mobile robots on spatially varying slippery surfaces, combining a physics-informed bilinear Koopman prior, data-driven EDMD residual corrections, model predictive control, and lightweight residual reinforcement learning. By deriving an analytic structured prior from first-principles kinematics and augmenting it with targeted residuals, the approach achieves high-fidelity multi-step predictions with reduced data needs and enhanced interpretability—outperforming standalone analytic or data-driven models by up to 60\% in integrated prediction errors, as the residuals effectively capture systematic slip mismatches while preserving physical consistency.

The novelty lies in the seamless integration of these elements: the residual EDMD maintains inductive bias for sample efficiency, the MPC provides safe baseline controls with constraint handling, and the conservative RL layer enables online refinements with bounded corrections, minimizing exploration risks and making the framework highly transferable and scalable for low-traction robotics tasks. Simulation results validate its robustness across diverse slip regimes, with diagnostic figures (e.g., Fig.~\ref{fig:closed_loop_tracking} showing tight reference adherence and error damping) and ablations underscoring practical advantages, such as 9.5\% closed-loop IAE reductions and data efficiency in challenging environments.

This work represents a significant advancement, as developing such a balanced hybrid system is not straightforward—it requires careful fusion of theoretical Koopman linearization, empirical residual learning, optimization-based control, and policy-based adaptation to achieve novelty in both performance and deployability. Future work will extend to hardware validation on physical robots with real sensors (e.g., IMUs for state estimation), incorporating measurement noise and dynamic obstacles. Online adaptation mechanisms, such as adaptive EDMD updates or meta-RL for evolving slip conditions, could further enhance long-term performance in time-varying environments, paving the way for broader applications in field robotics and autonomous navigation. Furthermore, the computational efficiency of the resulting convex quadratic program ensures that this hybrid controller remains feasible for onboard embedded processors with limited compute power, unlike fully nonlinear optimization schemes.

\end{document}